\documentclass[twocolumn]{aastex702}
\usepackage{amsmath}
\usepackage{booktabs}
\usepackage{etoolbox}
\usepackage[noadjust]{marginnote}
\makeatletter
\patchcmd{\titleblock@produce}
  {\expandafter\produce@RRAP\expandafter{\centerline{\@submitted\hbox to 20pt{\hfill}}\vskip12pt}}
  {\centerline{\@submitted\hbox to 20pt{\hfill}}\vskip12pt}
  {}{\PackageError{ms_apjl}{Unable to fix the submission-line layout}{Check the AASTeX title-block definition.}}
\makeatother
\hypersetup{hypertexnames=false}
\DeclareRobustCommand{\reviewtag}[1]{\mbox{\normalfont\footnotesize\bfseries\textcolor{red}{#1}}}
\makeatletter
\DeclareRobustCommand{\reviewmark}[1]{%
  \leavevmode\begingroup
  \@twosidefalse
  \ifdim\columnwidth<\textwidth\@twocolumntrue\else\@twocolumnfalse\fi
  \marginnote[\nolinenumbers\raggedleft\reviewtag{#1}]{\nolinenumbers\raggedright\reviewtag{#1}}[7pt]%
  \endgroup}
\makeatother

\submitjournal{ApJS}
\makeatletter
\def\@submitted{Accepted for publication in ApJS}
\makeatother
\shorttitle{AMS residual modulation}
\shortauthors{Ge et al.}

\begin{document}

\title{\texorpdfstring{Residual modulation in AMS cosmic-ray fluxes across the Solar Cycle 24 magnetic-polarity reversal}{Residual modulation in AMS cosmic-ray fluxes across the Solar Cycle 24 magnetic-polarity reversal}}

\author[0000-0002-4704-0566]{Ting-Ting Ge}
\affiliation{School of Physics and Astronomy, Sun Yat-sen University, Zhuhai 519082, China}
\email{}

\author[0000-0003-3649-2476]{Jie Feng}
\affiliation{School of Science, Shenzhen Campus, Sun Yat-sen University, Shenzhen 518107, China}
\affiliation{Guangdong Provincial Key Laboratory of Advanced Particle Detection Technology, Dongguan, 523803, China}
\email[show]{fengj77@mail.sysu.edu.cn}

\author[0000-0003-1182-7487]{Su-Jie Lin}
\affiliation{State Key Laboratory of Physical Oceanography, Ocean University of China, Qingdao 266100, China}
\affiliation{Joint Laboratory for Ocean-Mathematics and Physics Frontier Interdisciplinary Science, Qingdao 266100, China}
\email[show]{linsj@ouc.edu.cn}

\author{Hai-Feng Zhou}
\affiliation{School of Physics, Sun Yat-sen University, Guangzhou 510275, China}
\email{}

\author[0000-0002-1262-7375]{Pak-Hin Thomas Tam}
\affiliation{School of Physics and Astronomy, Sun Yat-sen University, Zhuhai 519082, China}
\email[show]{tanbxuan@mail.sysu.edu.cn}

\correspondingauthor{Jie Feng, Su-Jie Lin, and Pak-Hin Thomas Tam}

\begin{abstract}
We search for polarity-associated structure in positron and antiproton fluxes after removing their common solar-modulation trends.
The analysis uses Alpha Magnetic Spectrometer (AMS) measurements from 2011 to 2022, spanning the Solar Cycle 24 magnetic-polarity reversal, with protons and electrons as same-charge references for positrons and antiprotons.
Across the measured rigidity range, the phase-averaged residual ratios remain within $2\%$ of unity.
The combined high-rigidity residuals have positive central values in both channels, but neither reaches detection significance.
The significance of the negative-channel residual at 11.0--41.9\,GV ranges from $1.6\sigma$ to $2.7\sigma$ for assumed inter-bin correlations $0\leq\rho\leq1$. Scaling each bin's uncertainty by $\sqrt{\chi^2/\mathrm{ndf}}$ of its baseline fit reduces the range to 1.3--2.2$\sigma$.
In three 36-epoch windows after the reversal, the negative-channel residual changes sign.
The residuals could reflect incomplete cancellation of solar modulation between the target and reference species. 
Testing whether incomplete cancellation can account for these residuals requires time-dependent transport model fluxes analyzed with the same residual procedure as the AMS data. We report the residual amplitudes for comparison with transport and source models.
\end{abstract}

\section{Introduction}\label{sec:intro}

\begin{figure*}
\centering
\includegraphics[width=\textwidth]{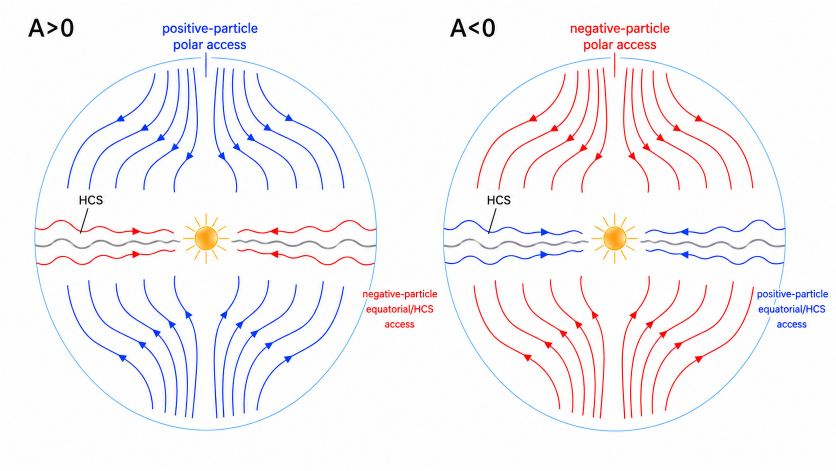}
\caption{Schematic of charge-sign-dependent drift access in the heliosphere. Positive particles preferentially access the inner heliosphere through polar regions during $A>0$ epochs and through the equatorial HCS during $A<0$ epochs. Negative particles follow the opposite ordering. The gray band denotes the HCS, and arrows indicate inward access paths. This convention fixes the phase ordering used in the residual analysis.}
\label{fig:drift-access}
\end{figure*}

\citet{Parker1965} described Galactic cosmic-ray modulation with a transport equation that includes spatial diffusion, solar-wind convection, adiabatic energy changes, and particle drifts. Later reviews emphasize that solar modulation depends on rigidity, time, and charge sign~\citep{Potgieter2013,Engelbrecht2022}. 
Drift effects include gradient-curvature drift in the large-scale HMF and current-sheet drift associated with the wavy heliospheric current sheet (HCS), whose tilt angle varies with solar activity. \citet{Jokipii1977} showed that the drift direction depends on both particle charge and HMF polarity; \citet{Potgieter2014} reviewed the resulting charge-sign dependence. We denote the global HMF polarity by $A$: $A>0$ ($A<0$) when the field points outward from (inward toward) the Sun in the northern hemisphere, and the sense of drift is set by the product $qA$ of this polarity with the particle charge $q$. In the drift-access picture, during $A>0$ epochs positive particles preferentially access the inner heliosphere through the polar regions, whereas negative particles preferentially access it along the equatorial HCS. During $A<0$ epochs this ordering is reversed. The phase ordering in Figure~\ref{fig:drift-access} follows this pole--equator interchange. A drift interpretation is considered separately in Section~\ref{sec:origin}.

\newpage
The HMF polarity reverses during each solar maximum. Two successive reversals constitute the 22-year magnetic cycle in cosmic-ray modulation~\citep{Owens2013,Potgieter2013}. During a reversal, the HCS tilt evolves and the fixed-polarity drift-access picture does not apply. 
\citet{Sun2015} report a global axial-dipole sign change in October 2013 and an asynchronous hemispheric reversal extending into 2014; \citet{Janardhan2018} further discuss the extended reversal. We assign AMS epochs to two operational polarity phases using 1 January 2014 as the boundary, which we fix based on these independent measurements before calculating the phase ratios. We test the effect of the extended reversal in Section~\ref{sec:robustness}.

Using PAMELA measurements of electrons and positrons from 2006 to 2015, \citet{Adriani2016} reported charge-sign dependence in the positron-to-electron ratio across the 2013--2014 reversal. AMS has since reported time-resolved proton, helium, electron, positron, and antiproton fluxes~\citep{AMSProtonHelium2018,AMSElectronPositron2018,AMSPositron2023,AMS2025}. Previous analyses have modeled these fluxes directly or inferred effective modulation parameters~\citep{Maccione2013,Cholis2016,KuhlenMertsch2019,CholisMcKinnon2022,Song2022}. Recent models include time-dependent drift and HCS evolution~\citep{Boschini2020,Aslam2023,Zhang2026HELPROP}. 
Here we instead fit the AMS positron and antiproton time series to same-charge reference fluxes and analyze the resulting residual ratios. Departures from unity quantify the target species' time dependence relative to its reference flux.

\section{A same-charge residual modulation observable}\label{sec:observable}

\begin{figure*}
\centering
\includegraphics[width=\textwidth]{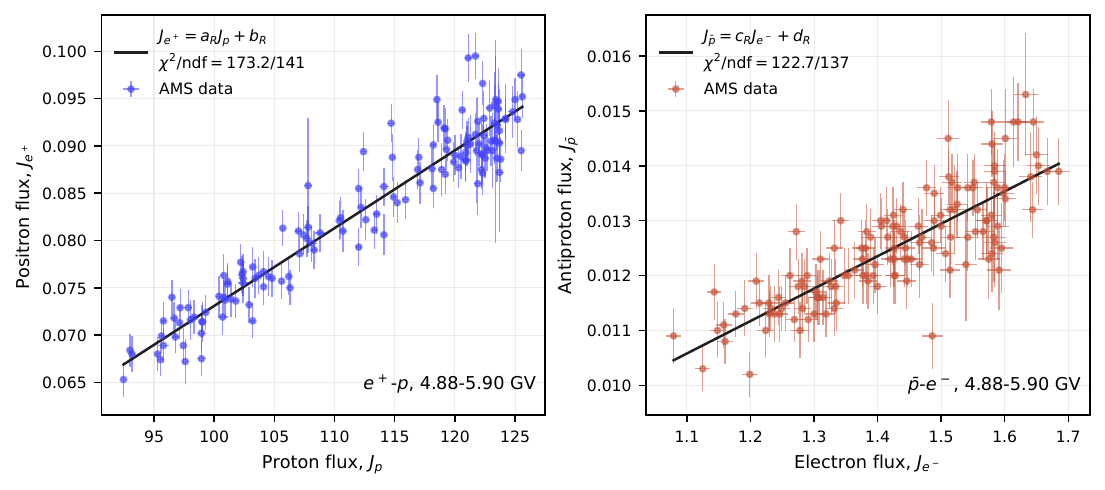}
\caption{Same-charge linear fits in the $4.88$--$5.90\,{\rm GV}$ bin. Left: positron versus proton flux. Right: antiproton versus electron flux. Flux units are ${\rm m^{-2}\,sr^{-1}\,s^{-1}\,GV^{-1}}$. Points are 27-day AMS measurements, with statistical and time-dependent systematic uncertainties. Solid lines show the weighted fits of Equations~(\ref{eq:positive-baseline}) and (\ref{eq:negative-baseline}). Each panel lists the fitted form and $\chi^2/{\rm ndf}$.}
\label{fig:linear-baselines}
\end{figure*}

We use protons as the positron reference and electrons as the antiproton reference. 
In each rigidity bin, we fit the linear same-charge baseline,
\begin{equation}
J_{e^+}^{\rm base}(t,R) = a_R\,J_p(t,R) + b_R,
\label{eq:positive-baseline}
\end{equation}
for the positive-charge pair, where $J_p$ is the proton reference flux and $J_{e^+}^{\rm base}$ is the predicted positron flux, and
\begin{equation}
J_{\bar p}^{\rm base}(t,R) = c_R\,J_{e^-}(t,R) + d_R,
\label{eq:negative-baseline}
\end{equation}
for the negative-charge pair, with $J_{e^-}$ the electron reference flux. 
The fit absorbs constant offsets and components proportional to the reference time series. An additional source contributes to the residual only through time dependence that survives the fit.
At fixed rigidity, a target species and its same-charge reference can still be modulated differently, particularly at low rigidity, because they differ in speed, interstellar spectrum and adiabatic energy losses \citep{Ngobeni2020,PotgieterVos2017,Potgieter2021}. 
The free slope and intercept of each baseline allow different fractional modulation amplitudes.
Figure~\ref{fig:linear-baselines} shows the fits in the $4.88$--$5.90\,{\rm GV}$ bin together with their $\chi^2/{\rm ndf}$, and  the fitted lines provide the baseline predictions used below.

Each time-dependent residual ratio is defined as the measured target flux divided by its same-charge baseline prediction,
\begin{equation}
\begin{aligned}
Q_+(t,R)&=\frac{J_{e^+}(t,R)}{a_R J_p(t,R)+b_R},\\
Q_-(t,R)&=\frac{J_{\bar p}(t,R)}{c_R J_{e^-}(t,R)+d_R}.
\end{aligned}
\label{eq:residual-ratios}
\end{equation}
Figure~\ref{fig:residual-time} shows $Q_\pm(t,R)$ in the $4.88$--$5.90$, $7.09$--$8.48$, and $22.8$--$41.9\,{\rm GV}$ bins. 
The polarity-phase ratios are defined as
\begin{equation}
P_+(R)=\frac{\langle Q_+\rangle_{A>0}}{\langle Q_+\rangle_{A<0}},
\qquad
P_-(R)=\frac{\langle Q_-\rangle_{A<0}}{\langle Q_-\rangle_{A>0}},
\label{eq:phase-ratios}
\end{equation}
where $\langle Q_\pm\rangle_{A>0}$ and $\langle Q_\pm\rangle_{A<0}$ denote the inverse-variance-weighted means of $Q_\pm(t,R)$ over the epochs assigned to the two phases.
The phase ordering is reversed between the two charge signs so that, in both cases, $P_\pm$ compares the polar-access phase with the equatorial/HCS-access phase. Thus $P_+>1$ means the positron residual is larger in the positive-particle polar-access phase ($A>0$), and $P_->1$ means the antiproton residual is larger in the negative-particle polar-access phase ($A<0$).

Here ``polar'' and ``equatorial'' denote heliospheric drift-access paths. Arrival-direction anisotropy is a separate observable~\citep{MoleroGonzalez2023AMSAnisotropy,Velasco2024}. Section~\ref{subsec:galprop} defines a static spatial-curvature ratio computed with GALPROP~\citep{Strong1998,Strong2007} for the magnitude comparison.

\section{Data and methods}\label{sec:methods}

\subsection{AMS time-dependent fluxes and epoch matching}\label{subsec:data}
We analyze the 27-day Bartels-rotation fluxes of protons, positrons, electrons, and antiprotons reported by \citet{AMS2025} over the common range $1.00$--$41.9\,{\rm GV}$. The 11 intervals are bounded by $1.00$, $1.92$, $2.97$, $4.02$, $4.88$, $5.90$, $7.09$, $8.48$, $11.0$, $16.6$, $22.8$, and $41.9\,{\rm GV}$. Within each bin, we retain only rotations available for both species in a pair. This gives 143 positron--proton epochs and 139 antiproton--electron epochs per bin. The matched coverage extends from 15 May 2011 to 20 May 2022. The proton and electron series are the positive- and negative-charge reference time series, respectively.

\subsection{Same-charge empirical baselines}\label{subsec:baselines}
The fits in Equations~(\ref{eq:positive-baseline}) and (\ref{eq:negative-baseline}) are performed separately in each rigidity bin using a first-order errors-in-variables approximation. Statistical and time-dependent systematic uncertainties from \citet{AMS2025} are added in quadrature. The prediction variance includes the reference-flux uncertainty and the fitted-parameter covariance. The nominal phase-ratio calculation assumes independent epochs; the covariance assumptions and correlation tests are detailed in Appendix~\ref{subsec:appendix-baseline} and Section~\ref{sec:robustness}, respectively.

\subsection{Residual ratios, phase averaging, and combined significance}\label{subsec:phase}
For each epoch, we propagate the measured-flux and baseline-prediction uncertainties to $Q_\pm$ as defined in Equation~(\ref{eq:residual-ratios}). For the phase comparison, we divide the matched coverage into an $A<0$ phase (15 May 2011 to 31 December 2013) and an $A>0$ phase (1 January 2014 to 20 May 2022). The boundary is an operational proxy for the HMF reversal. The phase-boundary tests address the continuous HCS-tilt evolution and mixed-polarity transition. In each phase the weighted-mean residual $\langle Q\rangle$ is computed with inverse-variance weights, and the phase ratios $P_\pm$ follow from Equation~(\ref{eq:phase-ratios}). The high-rigidity summary combines the three bins with lower edges above $10\,{\rm GV}$ using an inverse-variance-weighted mean of $P_\pm-1$, with significance $z=(P_\pm-1)/\sigma$.

\subsection{GALPROP diagnostic of local spatial structure}\label{subsec:galprop}
To compare the magnitude of static Galactic spatial structure with $P_\pm$, we use GALPROP~\citep{Strong1998,Strong2007} to construct same-charge local spatial-curvature ratios $G_{e^+/p}$ and $G_{\bar p/e^-}$. The symmetric sampling, interpolation, and uncertainty calculation are given in Appendix~\ref{subsec:appendix-galprop}. This diagnostic omits time-dependent heliospheric processes and has a Galactic vertical--radial geometry distinct from the polar--equatorial ordering of $P_\pm$. Figure~\ref{fig:data-model-comparison} therefore provides a magnitude comparison rather than a transport mapping.


\section{Residuals across the Solar Cycle 24 polarity reversal}\label{sec:results}

\begin{figure*}
\centering
\includegraphics[width=\textwidth]{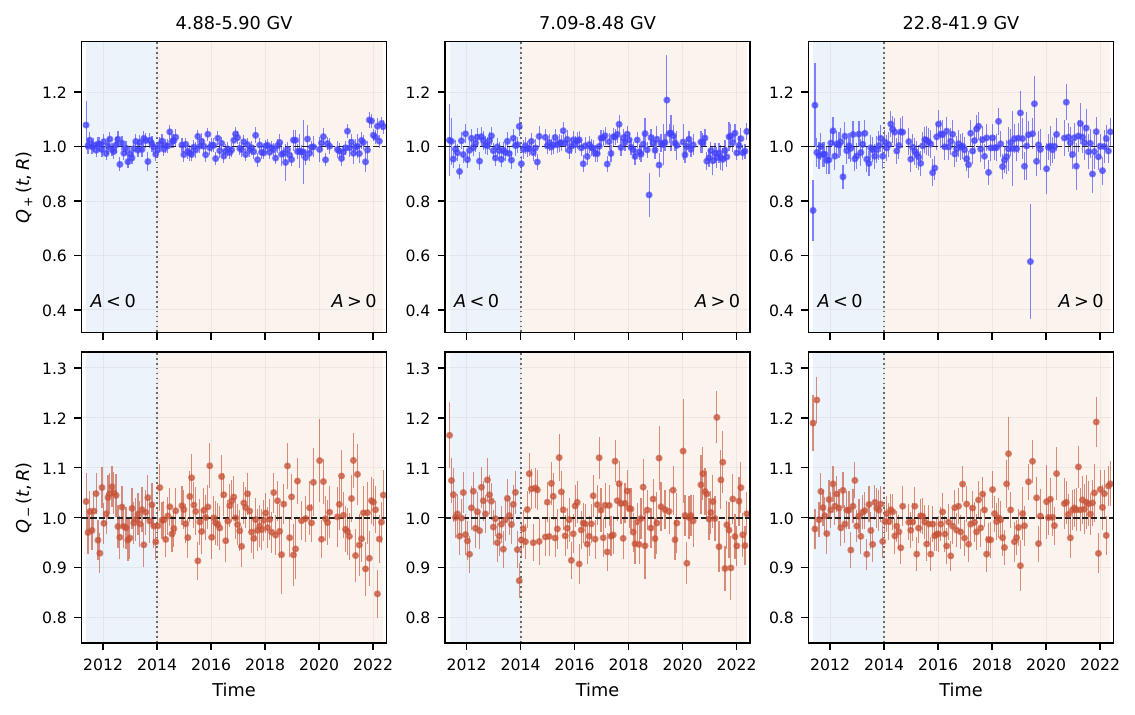}
\caption{Residual ratios $Q_+(t,R)$ and $Q_-(t,R)$ in the three rigidity bins labeled in the panels. The top row shows the positron--proton ratio and the bottom row the antiproton--electron ratio. The dashed line marks unity. Shading denotes the two polarity phases separated at 1 January 2014, with each 27-day epoch assigned by its start date. In the adopted drift-access convention, $A>0$ gives polar access to positive particles and equatorial/HCS access to negative particles, with the assignments reversed for $A<0$. Phase averages of these residuals define $P_+$ and $P_-$.}
\label{fig:residual-time}
\end{figure*}

\begin{figure*}[t]
\centering
\includegraphics[width=0.49\textwidth]{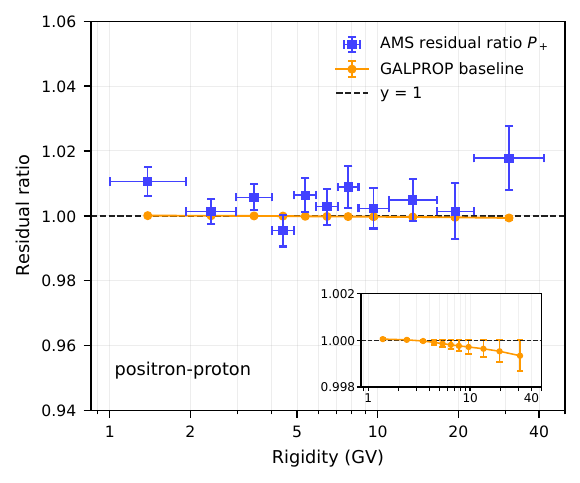}\hfill
\includegraphics[width=0.49\textwidth]{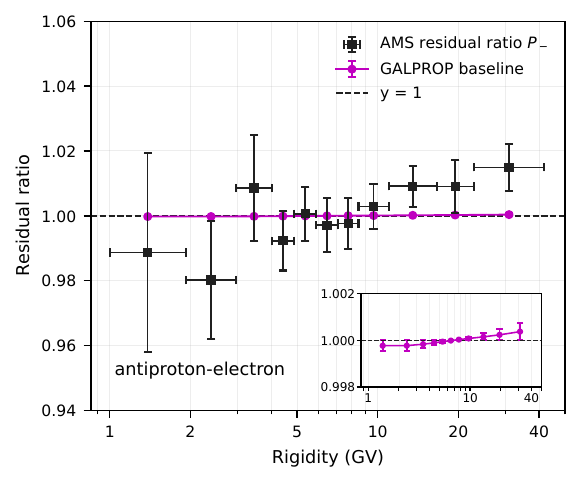}
\caption{Phase-averaged residual ratios and GALPROP local spatial-curvature ratios. Left: $P_+(R)$ for positrons relative to protons. Right: $P_-(R)$ for antiprotons relative to electrons. AMS points give the polarity-associated residual ratios, whereas GALPROP markers and lines give $G_{e^+/p}(R)$ and $G_{\bar p/e^-}(R)$. The insets expand the vertical scale for the GALPROP ratios. The GALPROP quantities describe static Galactic spatial structure, whereas the AMS ratios describe temporal solar modulation.}
\label{fig:data-model-comparison}
\end{figure*}

Figure~\ref{fig:residual-time} shows $Q_+(t,R)$ and $Q_-(t,R)$ in three rigidity bins, with the operational phase boundary at 1 January 2014. Figure~\ref{fig:data-model-comparison} gives the phase ratios $P_+(R)$ and $P_-(R)$ over the full rigidity range. 

\subsection{Positive-charge pair: positrons and protons}\label{sec:Positive-charge}
Across the measured range, $P_+(R)$ varies from $0.995$ to $1.018$ (Figure~\ref{fig:data-model-comparison}, left), reaching its maximum in the $22.8$--$41.9\,{\rm GV}$ bin: $P_+=1.018\pm0.010$. At lower rigidities, $P_+(1.00\text{--}1.92\,{\rm GV})=1.011\pm0.004$ and $P_+(7.09\text{--}8.48\,{\rm GV})=1.009\pm0.006$. After division by the proton baseline, the phase-averaged positron residual ratios range from $0.5\%$ below to $1.8\%$ above unity. These offsets could arise from species-dependent transport, including velocity and spectral-response effects, or from incomplete cancellation of secular solar modulation.

\subsection{Negative-charge pair: antiprotons and electrons}\label{sec:Negative-charge}
The negative-channel ratios also remain statistically consistent with unity and range from $0.980$ to $1.015$ (Figure~\ref{fig:data-model-comparison}, right). Their uncertainty is largest in the $1.00$--$1.92\,{\rm GV}$ bin, where $P_-=0.989\pm0.031$, compared with $0.004$ for the positive channel in the same bin. The lower antiproton flux contributes to this difference. 
Unlike the other species, the antiproton spectrum turns over at around 3 GV because of secondary-production kinematics \citep{Moskalenko2002,AMS2025}. The resulting spectral curvature can produce a modulation response different from the electron reference, particularly at low rigidity.

The three high-rigidity values are $1.009\pm0.006$, $1.009\pm0.008$, and $1.015\pm0.007$ in the $11.0$--$16.6$, $16.6$--$22.8$, and $22.8$--$41.9\,{\rm GV}$ bins, respectively. The complete rigidity-bin values and the high-rigidity combinations are reported in Appendix~\ref{subsec:appendix-phase}.

\section{Sensitivity tests for the residual observable}\label{sec:robustness}

We test the combined 11.0--41.9\,GV residuals against the phase boundary, baseline, error model, time window and solar activity. Tables~\ref{tab:supp-robustness} and \ref{tab:ssn_tests} list the results.
\subsection{Phase boundary and reversal interval} 
The phase boundary is scanned over 2013.0--2015.0. 
We also compare residual means before, during, and after 1 January 2013--31 December 2014, assigning all overlapping epochs to the transition group and excluding this group from the phase comparison. We retain the full-period baselines.
The negative-channel local significance is largest at the nominal 2014.0 boundary ($2.7\sigma$)
and falls to $1.9\sigma$ and $1.5\sigma$, respectively, for the 2014.5 and 2015.0 boundaries, which allow for a possible delay in the cosmic-ray response.
Across the phase-boundary scan, $P_+-1$ ranges from $0.005$ to $0.012$ and $P_--1$ from $0.006$ to $0.011$. 
The three group means are listed in Table~\ref{tab:supp-robustness}. In both channels, the transition means are consistent with unity and close to the post-transition means. Excluding this group gives $P_+-1=0.011\pm0.006$ and $P_--1=0.012\pm0.005$, with nominal significances of $1.9\sigma$ and $2.3\sigma$, respectively.
In the nominal comparison, we omit the rotations starting on 15 May and 8 July 2011 (Figure~\ref{fig:residual-time}) from all three high-rigidity bins and retain the full-period baselines without refitting. This reduces $P_--1$ from $0.009$ to $0.005$ in both the 11.0--16.6 and 16.6--22.8\,GV bins and from $0.015$ to $0.009$ in the 22.8--41.9\,GV bin. The combined 11.0--41.9\,GV residual decreases from $0.0110\pm0.0041$ ($2.7\sigma$) to $0.0063\pm0.0042$ ($1.5\sigma$) for independent bins (Table~\ref{tab:supp-robustness}). The high-rigidity negative-channel residual therefore depends substantially on these two rotations.
In the 22.8--41.9\,GV bin, the full-period slope is $(-0.17\pm0.70)\times10^{-2}$ (Table~\ref{tab:short-window-fits}). The electron flux therefore removes almost no time dependence, and $Q_-$ follows the normalized antiproton flux. This bin also contributes most to the combined central value. 

\subsection{Baseline construction} 
The linear baseline is replaced by log-linear, ODR-linear, and raw-ratio constructions. With $x$ and $y$ denoting the reference and target fluxes, respectively, the log-linear model fits $\ln y=\alpha\ln x+\beta$. ODR-linear fits $y=kx+b$ using orthogonal distance regression with uncertainties in both fluxes. The raw-ratio construction uses $y/x$ directly without fitting a baseline. 
The log-linear and ODR baselines give $P_+-1=0.006\pm0.005$ and $0.007\pm0.005$, and $P_--1=0.011\pm0.004$ and $0.012\pm0.005$, respectively. The raw-ratio value in the negative channel is $0.015\pm0.004$ ($3.6\sigma$), compared with $0.011\pm0.004$ ($2.7\sigma$) for the nominal linear baseline.
We independently refit both slope and intercept in four windows: 2011--2013, 2014--2016, 2017--2019, and 2020--2022 (Table~\ref{tab:short-window-fits}). At $11.0$--$41.9\,{\rm GV}$, the $\chi^2/{\rm ndf}$ values range from $0.48$ to $1.29$ for the positive channel and from $0.73$ to $2.12$ for the negative channel. 
The fitted slope can change sign between windows, suggesting that the full-period slope partly reflects the contrast between solar maximum and minimum, with the polarity reversal occurring near solar maximum.
A steady additive flux at Earth remains degenerate with the intercept in these fits. Across the boundary and baseline variations, both combined central values remain positive. 

\subsection{Permutation tests and inter-bin correlation}
\label{sec:5.3}
In 50{,}000 random phase-label permutations, the number of post-2014 epochs is held fixed. Random calendar splits are drawn from 2012.0--2021.5. Because the epochs are not exchangeable in time, these tail fractions are descriptive diagnostics rather than exact p-values. 
The one-sided tail fractions are $0.068$ for the positive channel and $0.0093$ for the negative channel. Random calendar splits increase the negative-channel tail fraction to $0.046$, so this fraction depends on time ordering. 
We impose an assumed common pairwise correlation $\rho\in\{0,0.1,0.25,0.5,1\}$ on the total uncertainties of the three high-rigidity $P_{\pm}$ values and recompute the combined significance. 
Increasing $\rho$ leaves the central values unchanged and increases their combined uncertainties. The negative-channel significance decreases from $2.7\sigma$ at $\rho=0$ to $1.6\sigma$ at $\rho=1$.
To test how excess scatter in the full-period negative-channel fits ($\chi^2/\mathrm{ndf}=1.32$--$1.50$, Table~\ref{tab:short-window-fits}) affects this range, we scale the phase-ratio uncertainty in each of the three high-rigidity bins by $\sqrt{\chi^2/\mathrm{ndf}}$ from its fit and recompute the inverse-variance weights. The significance then ranges from $2.2\sigma$ at $\rho=0$ to $1.3\sigma$ at $\rho=1$.

\subsection{Time dependence after the reversal} 
We compare the full pre-2014 phase with the first, middle, and last 36 available post-2014 epochs, matching the 36 pre-2014 epochs, using Equation~(\ref{eq:phase-ratios}) and the full-period baselines. Adjacent windows share up to three epochs and all comparisons share the pre-2014 data, so they are not independent. The negative-channel residual changes from $0.023\pm0.005$ ($4.7\sigma$) to $0.012\pm0.005$ ($2.4\sigma$) and then to $-0.008\pm0.005$ ($-1.6\sigma$). The positive-channel values are $0.003\pm0.006$, $0.008\pm0.006$, and $0.010\pm0.006$.

\subsection{Solar activity} 
We use SILSO V2.0 daily sunspot numbers (SSN)\footnote{WDC-SILSO, Royal Observatory of Belgium, Brussels: \url{https://doi.org/10.24414/qnza-ac80}.} to compare residuals between activity groups and between SSN-matched polarity phases.
SSN provides daily coverage and yields more pre- and post-2014 pairs than the HCS tilt angle at both the zero and eight-month lags.
At zero lag, we average the daily SSN over each AMS epoch. 
For the activity comparison, we split all epochs, regardless of polarity, at the full-period median SSN of 47.85, computed over unique epoch dates. 
We define the activity ratio $D_{\rm act,\pm} = \langle Q_\pm\rangle_{\rm high}/\langle Q_\pm\rangle_{\rm low}$, with $\langle Q_\pm\rangle$ averaged over epochs with SSN above and at or below the threshold.
\citet{Tomassetti2017} report that cosmic-ray modulation lags solar activity by about eight months. 
The lag varies between about 2 and 14 months over the 22-year cycle and depends on charge sign \citep{Tomassetti2022, CALET2026}. 
We therefore repeat the activity split using SSN averaged over 27 days starting eight months before each epoch, so that the zero- and eight-month lags represent short- and long-lag cases.
The median threshold is 42.30, with the rest of the analysis unchanged. 

For the phase comparison, we exclude epochs overlapping $2013.0\le t<2015.0$ as an operational reversal window and pair the remaining pre- and post-2014 epochs one-to-one, without replacement, within their common SSN range. 
The matching uses only epoch dates and SSN. It maximizes the number of pairs and then minimizes the total SSN separation. 
The caliper for each channel is $0.2[(s_{\rm pre}^{2}+s_{\rm post}^{2})/2]^{1/2}$, where $s$ is the SSN standard deviation of each retained phase before the common-range restriction.
At zero lag, the common range is 42.30--101.41 and the caliper is $\simeq5.12$ in both channels.
The match gives 13 pairs, with mean SSN 73.74 and 73.05 for the pre- and post-2014 samples (Table~\ref{tab:ssn_tests}).
With the eight-month-lagged SSN, the common range is 22.59–117.52 and the calipers are 6.63 and 6.66 for the positive and negative channels. 
The same 18 pairs are selected in both channels, with mean SSN 59.50 and 59.57 for the pre- and post-2014 samples.

At 11.0--41.9 GV and zero lag, the activity contrasts $D_{\rm act,\pm} - 1$ are consistent with zero in both channels, and the SSN-matched phase residuals are $(0.98\pm0.93)\%$ and $(2.67\pm0.85)\%$ for the positive and negative channels (Table~\ref{tab:ssn_tests}).
With the eight-month lag, the activity contrasts are $(0.09\pm0.40)\%$ and $(-1.52\pm0.36)\%$, and the 18-pair matched phase residuals are $(1.13\pm0.78)\%$ and $(1.43\pm0.71)\%$ for the positive and negative channels. 
At an eight-month lag, the negative-channel activity contrast has a nominal significance of $4.2\sigma$, suggesting that the residual remains associated with lagged solar activity after the baseline fit. The nominal significance of the SSN-matched phase contrast changes from $3.1\sigma$ at zero lag to $2.0\sigma$ at an eight-month lag, with different epochs matched in the two cases. With only one observed reversal, it remains difficult to distinguish the effects of solar activity and magnetic polarity.

\begin{table*}[ht!]
\centering
\caption{Robustness and sensitivity tests at $11.0$--$41.9\,\mathrm{GV}$.}
\label{tab:supp-robustness}
\begingroup
\small
\setlength{\tabcolsep}{6pt}
\renewcommand{\arraystretch}{1.08}
\begin{tabular*}{\textwidth}{@{\extracolsep{\fill}}lcccc@{}}
\toprule
\multicolumn{5}{@{}l}{\textbf{Residual amplitudes and nominal significance}\textsuperscript{a}} \\
 & \multicolumn{2}{c}{Positive ($e^+$--$p$)}
 & \multicolumn{2}{c}{Negative ($\bar p$--$e^-$)} \\
\cmidrule(lr){2-3}\cmidrule(l){4-5}
Test / variation & $P_+-1$ & $z_+$ & $P_--1$ & $z_-$ \\
\midrule
\textbf{Nominal: 2014.0, linear baseline}
 & $0.0066\pm0.0046$ & $1.4\sigma$ & $0.0110\pm0.0041$ & $2.7\sigma$ \\
\addlinespace[3pt]
\multicolumn{5}{@{}l}{\textit{Phase boundary and transition exclusion}} \\
\quad 2013.0 & $0.012\pm0.006$ & $2.2\sigma$ & $0.010\pm0.005$ & $2.0\sigma$ \\
\quad 2013.5 & $0.010\pm0.005$ & $2.0\sigma$ & $0.010\pm0.004$ & $2.3\sigma$ \\
\quad 2014.5 & $0.007\pm0.004$ & $1.6\sigma$ & $0.007\pm0.004$ & $1.9\sigma$ \\
\quad 2015.0 & $0.005\pm0.004$ & $1.1\sigma$ & $0.006\pm0.004$ & $1.5\sigma$ \\
\quad Excluding the 2013--2014 transition\textsuperscript{e}
 & $0.011\pm0.006$ & $1.9\sigma$ & $0.012\pm0.005$ & $2.3\sigma$ \\
Omitting two 2011 rotations\textsuperscript{f}
 & $0.005\pm0.005$ & $1.0\sigma$ & $0.006\pm0.004$ & $1.5\sigma$ \\
\addlinespace[3pt]
\multicolumn{5}{@{}l}{\textit{Alternative baseline / observable}} \\
\quad Log-linear & $0.006\pm0.005$ & $1.4\sigma$ & $0.011\pm0.004$ & $2.6\sigma$ \\
\quad ODR-linear & $0.007\pm0.005$ & $1.4\sigma$ & $0.012\pm0.005$ & $2.3\sigma$ \\
\quad Raw flux ratio & $0.006\pm0.005$ & $1.2\sigma$ & $0.015\pm0.004$ & $3.6\sigma$ \\
\addlinespace[3pt]
\multicolumn{5}{@{}l}{\textit{36-epoch post-2014 windows}\textsuperscript{b}} \\
\quad Early (first) & $0.003\pm0.006$ & $0.6\sigma$ & $0.023\pm0.005$ & $4.7\sigma$ \\
\quad Middle & $0.008\pm0.006$ & $1.4\sigma$ & $0.012\pm0.005$ & $2.4\sigma$ \\
\quad Late (last) & $0.010\pm0.006$ & $1.7\sigma$ & $-0.008\pm0.005$ & $-1.6\sigma$ \\
\addlinespace[5pt]
\midrule[0.4pt]
\multicolumn{5}{@{}l}{\textbf{Statistical diagnostics}} \\
Diagnostic & \multicolumn{2}{c}{Positive ($e^+$--$p$)} & \multicolumn{2}{c}{Negative ($\bar p$--$e^-$)} \\
\midrule
Inter-bin correlation\textsuperscript{c}: $\rho=0.00$ & \multicolumn{2}{c}{$1.4\sigma$} & \multicolumn{2}{c}{$2.7\sigma$} \\
\quad $\rho=0.10$ & \multicolumn{2}{c}{$1.3\sigma$} & \multicolumn{2}{c}{$2.4\sigma$} \\
\quad $\rho=0.25$ & \multicolumn{2}{c}{$1.2\sigma$} & \multicolumn{2}{c}{$2.2\sigma$} \\
\quad $\rho=0.50$ & \multicolumn{2}{c}{$1.0\sigma$} & \multicolumn{2}{c}{$1.9\sigma$} \\
\quad $\rho=1.00$ & \multicolumn{2}{c}{$0.8\sigma$} & \multicolumn{2}{c}{$1.6\sigma$} \\
\midrule
Random phase labels (tail fraction)\textsuperscript{d} & \multicolumn{2}{c}{$0.068$} & \multicolumn{2}{c}{$0.0093$} \\
Random calendar splits (tail fraction)\textsuperscript{d} & \multicolumn{2}{c}{$0.74$} & \multicolumn{2}{c}{$0.046$} \\
\end{tabular*}
\par\vspace{5pt}
\begin{tabular*}{\textwidth}{@{\extracolsep{\fill}}lcc@{}}
\toprule[0.4pt]
\multicolumn{3}{@{}l}{\textbf{Mean residual ratios across the transition}\textsuperscript{e}} \\
Time interval & $\langle Q_+\rangle$ & $\langle Q_-\rangle$ \\
\midrule
Before transition & $0.9909\pm0.0051$ & $1.0099\pm0.0045$ \\
Transition (2013--2014) & $1.0016\pm0.0044$ & $0.9988\pm0.0039$\makebox[0pt][l]{\quad\reviewtag{}} \\
After transition & $1.0017\pm0.0025$ & $0.9978\pm0.0023$ \\
\bottomrule
\end{tabular*}
\par\smallskip
\parbox{\textwidth}{\footnotesize
\textit{Notes.}\par
\textsuperscript{a} Residual amplitudes are dimensionless, with $1\sigma$ uncertainties; $z=(P_\pm-1)/\sigma$ is calculated before rounding. The phase ratios use post/pre for $P_+$ and pre/post for $P_-$. The nominal boundary is 2014.0.\par
\textsuperscript{b} First, middle, and last 36 post-2014 epochs, each compared with the full pre-2014 phase; adjacent windows share up to three epochs.\par
\textsuperscript{c} $\rho$ is the assumed common correlation of the total $P_\pm$ uncertainties among the three rigidity bins.\par
\textsuperscript{d} One-sided tail fractions are based on 50{,}000 trials and are descriptive diagnostics, not exact $p$-values.\par
\textsuperscript{e} All epochs overlapping $2013.0\leq t<2015.0$ are assigned to the transition group. The transition-excluded comparison omits this group and retains the full-period baselines. Mean residual ratios use fixed rigidity weights from the inverse variances of the full-period means; errors are $1\sigma$, and unity denotes no residual offset.\par
\textsuperscript{f} The rotations starting on 15 May and 8 July 2011 are omitted from all three rigidity bins; the full-period baselines are retained without refitting.\par}
\endgroup
\end{table*}

\begin{table*}[ht]
\centering
\caption{Phase and activity comparisons at $11.0$--$41.9\,\mathrm{GV}$.\textsuperscript{a}}
\label{tab:ssn_tests}
\begingroup
\small
\setlength{\tabcolsep}{7pt}
\renewcommand{\arraystretch}{1.15}
\begin{tabular}{@{}lrrcrrc@{}}
\toprule
 & \multicolumn{3}{c}{Positive channel}
 & \multicolumn{3}{c}{Negative channel} \\
\cmidrule(lr){2-4}\cmidrule(l){5-7}
\multicolumn{7}{@{}l}{\textit{Polarity-phase comparison}} \\
Sample & $N_{\rm pre}$ & $N_{\rm post}$ & $P_+-1$ (\%) 
       & $N_{\rm pre}$ & $N_{\rm post}$ & $P_--1$ (\%) \\
\midrule
All epochs 
 & 36 & 107 & $0.66\pm0.46$ ($1.4\sigma$) & 36 & 103 & $1.10\pm0.41$ ($2.7\sigma$)\\
SSN-matched\textsuperscript{b}
 & 13 & 13 & $0.98\pm0.93$ ($1.1\sigma$) & 13 & 13 & $2.67\pm0.85$ ($3.1\sigma$) \makebox[0pt][l]{\hspace{3em}} \\
SSN-matched, 8-month lag & 18 & 18 & $1.13\pm0.78$ ($1.4\sigma$) & 18 & 18 & $1.43\pm0.71$ ($2.0\sigma$) \\
\midrule
\multicolumn{7}{@{}l}{\textit{Activity comparison}\textsuperscript{c}} \\
Sample & $N_{\rm low}$ & $N_{\rm high}$ & $D_{{\rm act},+} - 1$ (\%) 
       & $N_{\rm low}$ & $N_{\rm high}$ & $D_{{\rm act},-} - 1$ (\%) \\
\midrule
Zero-lag SSN
 & 72 & 71 & $-0.29\pm0.40$ ($-0.7\sigma$) & 68 & 71 & $-0.21\pm0.37$ ($-0.6\sigma$) \makebox[0pt][l]{\hspace{3em}\reviewtag{}} \\
8-month-lag SSN\textsuperscript{d}
  & 72 & 71 & $+0.09\pm0.40$ ($0.2\sigma$) & 68 & 71 & $-1.52\pm0.36$ ($-4.2\sigma$) \\
\bottomrule
\end{tabular}
\endgroup
\par\smallskip
\parbox{\textwidth}{\footnotesize
\textit{Notes.}\par
\textsuperscript{a} $N$ counts epochs; errors are $1\sigma$. $P_+$ ($P_-$) is post/pre (pre/post), with the phase boundary at 2014.0.\par
\textsuperscript{b} SSN matching excludes epochs overlapping $2013.0\leq t<2015.0$; zero lag yields 13 pairs and an eight-month lag 18 pairs.\par
\textsuperscript{c} $D_{{\rm act},\pm}=\langle Q_\pm\rangle_{\rm high}/\langle Q_\pm\rangle_{\rm low}$ in both channels. Low/high groups use full-period median SSN thresholds: 47.85 (zero lag) and 42.30 (eight-month lag).\par
\textsuperscript{d} Replacing SSN by the Wilcox Solar Observatory classic-model HCS tilt angle at the eight-month lag, with a median threshold of $43.78^\circ$, gives $D_{\rm act,-}-1=(-1.11\pm0.37)\%$ ($-3.0\sigma$).\par}
\end{table*}


\section{Physical interpretation and astrophysical context}\label{sec:origin}

\emph{GALPROP spatial-curvature ratios.}
The plotted GALPROP deviations satisfy $|G_{e^+/p}-1|\lesssim7\times10^{-4}$ and $|G_{\bar p/e^-}-1|\lesssim4\times10^{-4}$ (Figure~\ref{fig:data-model-comparison}). These bounds correspond to $0.07\%$ and $0.04\%$, whereas the combined AMS central residuals are $0.66\%$ and $1.10\%$. The GALPROP calculation measures static local spatial curvature, whereas $P_\pm$ measures temporal phase ratios. This comparison sets a numerical scale and leaves local-interstellar contributions unconstrained.

\emph{Comparison with standard drift expectations.}
Because the residuals are grouped by polarity phase, we compare them with heliospheric drift expectations. In the negative channel, the three central values from $11.0$ to $41.9\,{\rm GV}$ are $1.009$, $1.009$, and $1.015$, which agree within their uncertainties. 
No statistically resolved low-to-high-rigidity trend appears in the positive channel. Although the drift coefficient can increase with rigidity, the standard calculations reviewed by \citet{Potgieter2013,Potgieter2014} and \citet{Engelbrecht2022} predict that observable charge-sign modulation peaks at low and intermediate rigidities and weakens as solar modulation decreases. However, the baseline is designed to remove the common time dependence of each same-charge pair, including a shared drift response. Testing whether drift can reproduce these values requires a time-dependent forward calculation analyzed with the same baseline and phase-ratio procedure as the data.

The negative-channel residual varies over the solar cycle, changing from $0.023\pm0.005$ to $-0.008\pm0.005$ across the post-2014 windows, 
so $\langle Q_- \rangle$ increases by about 3\% within the $A>0$ phase, compared with the 1.1\% difference between polarity phases. In both channels, the phase contrast arises mainly from epochs before the transition (Table~\ref{tab:supp-robustness}). The full-period linear baseline may only partly track the time variation, leaving an offset in the shorter pre-2014 phase that a single reversal cannot distinguish from a polarity effect.
Possible heliospheric explanations include time- or species-dependent diffusion and turbulence. Differences in spectral shape may also prevent complete cancellation between the target and reference species. A Parker-equation calculation must reproduce both the flux evolution and the rigidity dependence under the observed phase sequence.

\emph{Additional-component factorization.}
For a small local-interstellar source fraction, the derivation in Appendix~\ref{subsec:appendix-factorization} gives $P_i-1\simeq f_i^{\rm src}(\eta_{i,\rm polar}-\eta_{i,\rm eq})$. 
This scaling applies when  absorption of the source contribution by the fitted baseline is negligible.
For unit differential contrast, the equivalent positron and antiproton components above $10\,{\rm GV}$ have central values of order $10^{-5}\,{\rm m^{-2}\,sr^{-1}\,s^{-1}\,GV^{-1}}$; Appendix Figure~\ref{fig:residual-lis} shows the rigidity dependence.
At these rigidities, the mean AMS fluxes are roughly 10\%--25\% below the adopted LISs. The differential transmission contrast may be well below unity. If it is comparable in magnitude to $P_i-1$, a source explanation for the full phase contrast would require $f_i^{\rm src}\sim1$, beyond the small-fraction approximation in Equation~(\ref{eq:fsrc}).

\emph{Source-model requirements.}
Any source interpretation must supply both a local-interstellar component and its phase-dependent heliospheric transmission. Nearby pulsars have been proposed as contributors to the high-energy positron flux~\citep{HAWC2017,HooperHAWC2017}. For the $\approx157\,{\rm pc}$ bow-shock nebula of PSR\,J0437$-$4715, \citet{Bykov2019} predict a local positron contribution, whereas \citet{PetrovBykov2025} predict both positron and antiproton contributions. \citet{Rygl2012} place Cygnus\,X at $\approx1.4\,{\rm kpc}$. Gamma-ray observations identify it as a GeV--TeV accelerator and a super-PeVatron~\citep{Ackermann2011,LHAASOCygnus2024}. If residuals in both $e^+$ and $\bar p$ were established, purely magnetospheric pulsar production would be insufficient and hadronic re-acceleration could contribute. 
A model for either source class must reproduce the observed residual after time-dependent heliospheric modulation and application of the same baseline fit. The scale of order $10^{-5}\,{\rm m^{-2}\,sr^{-1}\,s^{-1}\,GV^{-1}}$ in Figure~\ref{fig:residual-lis} is the unit-contrast equivalent flux, not a required source flux.

Comparison across a second magnetic-polarity reversal would test whether the residual follows polarity or elapsed solar-cycle time. If a second reversal provides data with the same statistical weight and independent statistical errors, combining the two samples would reduce the statistical uncertainty by $\sqrt{2}$. This estimate excludes temporal correlations and systematic uncertainties. The corresponding transport calculation must include charge-sign drift, evolving diffusion, solar-wind structure, HCS tilt, and the reversal interval.

\section{Conclusions}\label{sec:conclusions}

Using AMS 27-day proton, positron, electron, and antiproton fluxes from 2011 to 2022, we form same-charge residual ratios over $1.00$--$41.9\,{\rm GV}$. The fitted reference relation in each pair removes the component linearly correlated with the same-charge time series before the nominal polar-access and equatorial/HCS-access phases are compared. For the three bins from $11.0$ to $41.9\,{\rm GV}$, we find $P_+-1=(6.6\pm4.6)\times10^{-3}$ for positrons relative to protons and $P_--1=(11.0\pm4.1)\times10^{-3}$ for antiprotons relative to electrons. 
For the linear baseline and assumed inter-bin correlations $0\leq\rho\leq1$, the significance spans $0.8$--$1.4\sigma$ in the positive channel and $1.6$--$2.7\sigma$ in the negative channel (Section~\ref{sec:robustness}). Rescaling the negative-channel uncertainties as in Section~\ref{sec:robustness} reduces this range to $1.3$--$2.2\sigma$. 
Across the baseline choices in Table~\ref{tab:supp-robustness}, the negative-channel significance ranges from $2.3$ to $2.7\sigma$ for independent bins and unscaled uncertainties.


Varying the phase boundary and baseline model leaves the combined high-rigidity residual amplitudes positive: $P_+-1$ ranges from $0.005$ to $0.012$, and $P_--1$ from $0.006$ to $0.012$. However, the negative-channel residual is not constant within the post-2014 period. It changes from $0.023\pm0.005$ in the first 36-epoch window to $-0.008\pm0.005$ in the last. Because the data cover only one magnetic-polarity reversal and the two polarity intervals have unequal durations, this time dependence cannot be separated from a polarity effect. We therefore interpret the result as a difference between the selected time intervals, not as evidence that magnetic polarity causes the residual.

Attribution requires a time-dependent calculation subjected to the same residual analysis. 
These residual amplitudes provide a basis for comparison with further AMS measurements and time-dependent transport calculations.


\section*{Data and code availability}
The AMS time-dependent fluxes are publicly available from the data release associated with the AMS Collaboration~\citep{AMS2025}. The derived residual products, fit parameters and covariances, GALPROP diagnostic, sensitivity-test outputs, and custom analysis code are deposited in a Zenodo record under the reserved DOI \texttt{10.5281/zenodo.20817502}. Editors and referees will receive a confidential reviewer link, and the record will be made public upon publication. 

\begin{acknowledgments}
This work was supported by a scholarship from the China Scholarship Council (CSC), the Guangdong Provincial Key Laboratory of Advanced Particle Detection Technology (Grant No.2024B1212010005), 
the Guangdong Provincial Key Laboratory of Gamma-Gamma Collider and Its Comprehensive Applications (2024KSYS001), Shenzhen Science and Technology Program (JCYJ2026061111090300), the Fundamental Research Funds for the Central Universities, and the Sun Yat-sen University Science Foundation. The authors thank C.~R.~Zhu for providing the numerical tables for the positron and antiproton local interstellar spectra.
OpenAI's GPT system, accessed through ChatGPT, was used for language editing and manuscript revision~\citep{OpenAI2026ChatGPT}; the authors reviewed and revised the resulting text and take full responsibility for the manuscript.
\end{acknowledgments}

\appendix
\restartappendixnumbering

\section{Technical Methods and Supporting Results}\label{app:technical}

\subsection{Same-charge baseline fits and uncertainty propagation}\label{subsec:appendix-baseline}

\begin{figure}[htbp]
\centering
\includegraphics[width=0.90\linewidth]{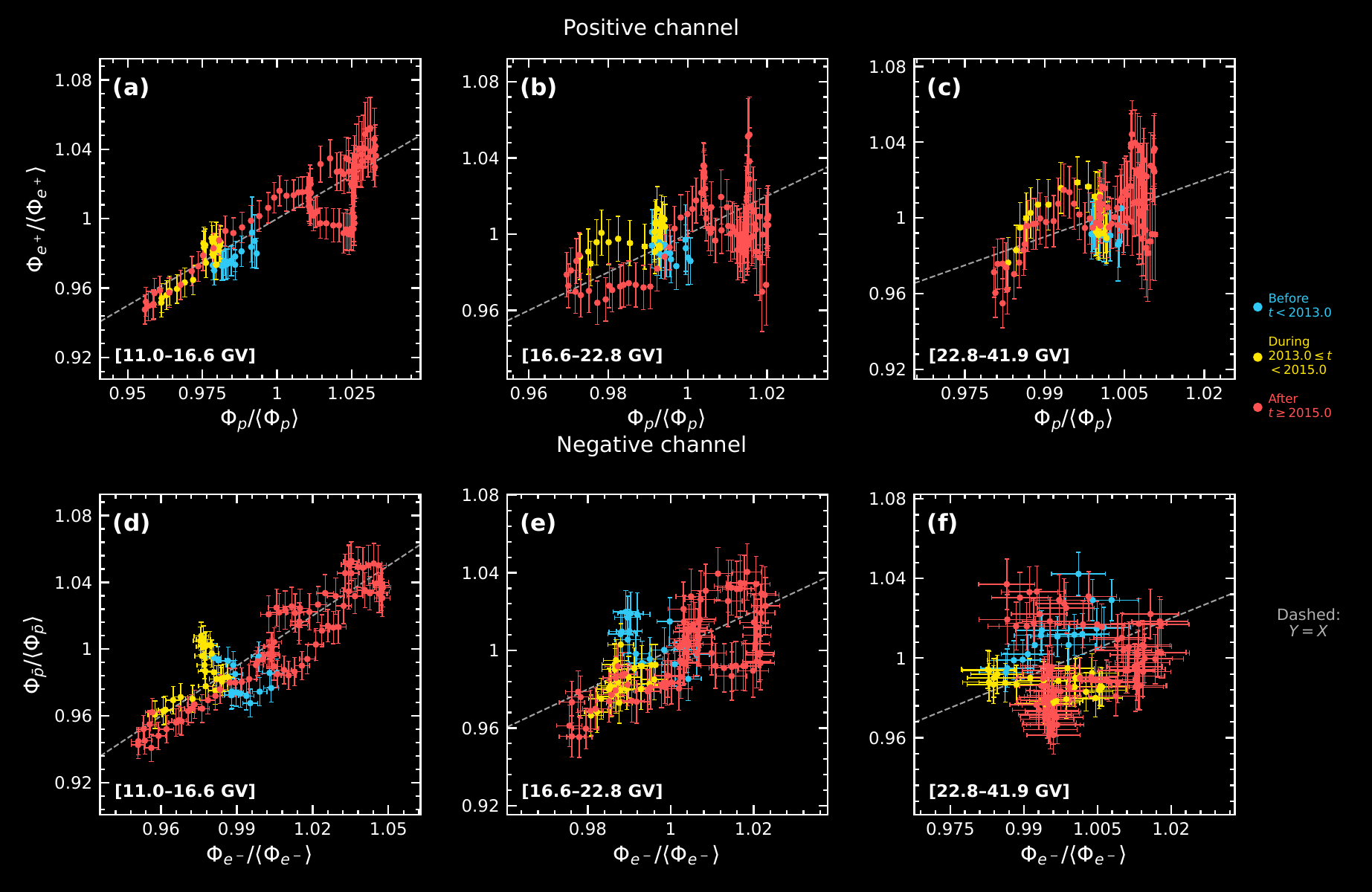}
\caption{Normalized flux correlations for the positive (top) and negative (bottom) channels in the 11.0--16.6, 16.6--22.8, and 22.8--41.9\,GV bins (left to right), using centered moving averages over 13 matched epochs. Blue, yellow, and red indicate $t<2013.0$, $2013.0\leq t<2015.0$, and $t\geq2015.0$, respectively, using the central epoch date. Error bars show propagated $1\sigma$ uncertainties assuming independent epochs and fixed normalization means. Dashed $Y=X$ lines show exact proportionality, not fitted models.}
\label{fig:channel-correlations}
\end{figure}

The fits in Equations~(\ref{eq:positive-baseline}) and (\ref{eq:negative-baseline}) are performed separately in each rigidity bin. For each point, we add in quadrature the statistical and time-dependent systematic uncertainties reported by \citet{AMS2025}. Because both coordinates have measurement errors, we use a first-order errors-in-variables approximation with effective variance
\begin{equation}
\sigma_{\rm eff}^2 = \sigma_y^2 + k_R^2\,\sigma_x^2,
\label{eq:eiv}
\end{equation}
where $x$ is the reference flux, $y$ the target flux, and $k_R$ the fitted slope ($a_R$ or $c_R$). Since $\sigma_{\rm eff}$ depends on $k_R$, we iterate the fit until the parameters converge. The baseline-prediction variance includes $k_R^2\sigma_x^2$ and the covariance of the fitted linear parameters. We include this parameter covariance in each pointwise variance but omit cross-epoch covariances and the covariance between an input datum and the fit that contains it. The phase-ratio uncertainties and $z$ values therefore assume independent epochs. No full covariance matrix across epochs, rigidity bins, and species is available. Section~\ref{sec:robustness} varies correlations among the three high-rigidity bins. Within-bin correlations introduced by the shared fit remain unmodeled. Table~\ref{tab:short-window-fits} lists the full-period and independent short-window free-intercept fits at 11.0–41.9 GV. Figure~\ref{fig:channel-correlations} shows the normalized flux correlations in both channels. 
For positrons and protons, the relation $\rm Y-1=k(X-1)$ reported by \citet{AMSPositron2023} corresponds to a linear relation in absolute fluxes with a generally nonzero intercept. Here X and Y are the proton and positron fluxes normalized to their respective means.

\subsection{GALPROP local spatial-curvature diagnostic}\label{subsec:appendix-galprop}

The GALPROP calculation omits the time-dependent heliospheric processes studied here, including solar modulation, the 2014 polarity reversal, HCS evolution, and charge-sign drift. The sampling offset is set from the Galactic spatial diffusion coefficient,
\begin{equation}
\Delta(\mathcal{R})=\lambda_{\rm mfp}(\mathcal{R})=\frac{3D_{xx}(\mathcal{R})}{v(\mathcal{R})},
\label{eq:mfp}
\end{equation}
with $D_{xx}$ the diffusion coefficient and $v$ the particle speed. Over $1.00$--$41.9\,{\rm GV}$, $\Delta$ spans $1.39$--$3.88\,{\rm pc}$. For each bin, four positions are sampled around the solar position, $(r_0,z_0)=(8\,{\rm kpc},0)$: $(r_0,z_0\pm\Delta)$ and $(r_0\pm\Delta,z_0)$. For each species the densities are combined into a symmetric vertical-to-radial ratio,
\begin{equation}
S_i(\mathcal{R})=\frac{n_i^{\rm up}+n_i^{\rm down}}{n_i^{\rm left}+n_i^{\rm right}},
\end{equation}
and the same-charge diagnostic is $G_{i/j}(\mathcal{R})=S_i(\mathcal{R})/S_j(\mathcal{R})$, evaluated as $G_{e^+/p}$ and $G_{\bar p/e^-}$. The calculation uses bilinear spatial interpolation and PCHIP interpolation in rigidity. The numerical interpolation uncertainty is the quadrature sum of the PCHIP-versus-linear rigidity difference and the bilinear-versus-nearest spatial difference. Symmetric sampling cancels the first-order spatial gradient, so $G_{i/j}$ measures local spatial curvature.

\startlongtable
\begin{deluxetable}{lcrrr@{\hspace{2em}}rrr}
\tabletypesize{\small}
\tablecaption{Full-period and independent short-window free-intercept fits at $11.0$--$41.9\,{\rm GV}$.\label{tab:short-window-fits}}
\tablehead{
\colhead{} & \colhead{} & \multicolumn{3}{c}{$e^+$--$p$} & \multicolumn{3}{c}{$\bar p$--$e^-$} \\
\cline{3-5} \cline{6-8}
\colhead{$R$ (GV)} & \colhead{Window} &
\colhead{Slope ($10^{-4}$)} & \colhead{Intercept ($10^{-3}$)} & \colhead{$\chi^2/{\rm ndf}$} &
\colhead{Slope ($10^{-2}$)} & \colhead{Intercept ($10^{-4}$)} & \colhead{$\chi^2/{\rm ndf}$}
}
\startdata
11.0--16.6 & Full & $4.06\pm0.50$ & $0.49\pm0.58$ & $142/141$ & $1.91\pm0.23$ & $4.44\pm1.99$ & $181/137$ \\
 & W1 & $1.65\pm1.72$ & $3.20\pm1.96$ & $35/34$ & $0.33\pm0.60$ & $18.24\pm5.22$ & $51/34$ \\
 & W2 & $5.70\pm1.08$ & $-1.36\pm1.21$ & $18/37$ & $1.61\pm0.58$ & $6.74\pm4.89$ & $54/37$ \\
 & W3 & $-0.77\pm3.04$ & $6.12\pm3.57$ & $33/36$ & $2.62\pm0.83$ & $-1.92\pm7.35$ & $35/32$ \\
 & W4 & $-1.21\pm2.22$ & $6.77\pm2.62$ & $36/28$ & $0.97\pm0.69$ & $13.20\pm6.20$ & $23/28$ \\
\hline
16.6--22.8 & Full & $3.69\pm1.00$ & $0.12\pm0.43$ & $156/141$ & $1.81\pm0.66$ & $3.90\pm1.74$ & $182/137$ \\
 & W1 & $2.91\pm3.20$ & $0.45\pm1.38$ & $33/34$ & $-0.80\pm1.43$ & $10.77\pm3.74$ & $61/34$ \\
 & W2 & $4.89\pm2.15$ & $-0.40\pm0.92$ & $42/37$ & $2.60\pm1.46$ & $1.72\pm3.80$ & $43/37$ \\
 & W3 & $2.40\pm5.01$ & $0.70\pm2.19$ & $45/36$ & $-1.91\pm1.72$ & $13.80\pm4.58$ & $23/32$ \\
 & W4 & $-0.53\pm3.39$ & $1.96\pm1.49$ & $33/28$ & $3.12\pm2.16$ & $0.57\pm5.74$ & $35/28$ \\
\hline
22.8--41.9 & Full & $4.64\pm1.66$ & $-0.13\pm0.21$ & $111/141$ & $-0.17\pm0.70$ & $2.60\pm0.43$ & $206/137$ \\
 & W1 & $4.50\pm5.23$ & $-0.12\pm0.65$ & $24/34$ & $0.40\pm1.49$ & $2.29\pm0.89$ & $72/34$ \\
 & W2 & $8.90\pm3.32$ & $-0.65\pm0.41$ & $25/37$ & $1.58\pm1.40$ & $1.50\pm0.85$ & $28/37$ \\
 & W3 & $0.64\pm7.32$ & $0.37\pm0.91$ & $35/36$ & $2.36\pm1.75$ & $1.05\pm1.07$ & $43/32$ \\
 & W4 & $4.73\pm5.42$ & $-0.14\pm0.68$ & $21/28$ & $-2.36\pm1.32$ & $4.00\pm0.80$ & $29/28$ \\
\enddata
\tablecomments{Full: 15 May 2011--20 May 2022, with 143 ($e^+$--$p$) and 139 ($\bar p$--$e^-$) epochs. W1--W4: 2011--2013, 2014--2016, 2017--2019, and 2020--2022 by epoch start date, with 36, 39, 38, and 30 epochs (34 in W3 for $\bar p$--$e^-$). Slopes and intercepts are $(a_R,b_R)$ for $e^+$--$p$ and $(c_R,d_R)$ for $\bar p$--$e^-$; intercepts are in ${\rm m^{-2}\,sr^{-1}\,s^{-1}\,GV^{-1}}$. Uncertainties are standard deviations from 5000 Gaussian flux perturbations with refitting and exclude measurement covariances; Full includes all four windows and is not independent of them.}
\end{deluxetable}

\subsection{Full rigidity-bin phase ratios}\label{subsec:appendix-phase}

Table~\ref{tab:phase-residual-ratios} gives the phase ratios for all rigidity bins. Under the independent-epoch approximation of Section~\ref{subsec:phase}, these uncertainties are propagated from the pointwise residual-ratio errors through the inverse-variance-weighted phase averages. Combining the three bins from $11.0$ to $41.9\,{\rm GV}$ by an inverse-variance-weighted mean of $P_\pm-1$ gives
\[
P_+ - 1 = (6.6 \pm 4.6) \times 10^{-3}
\]
for the positron--proton channel and
\[
P_- - 1 = (11.0 \pm 4.1) \times 10^{-3}
\]
for the antiproton--electron channel. Under the same approximation, the deviations from unity are $1.4\sigma$ and $2.7\sigma$. 
Increasing a common correlation of the total inter-bin uncertainties from $\rho=0$ to 1 reduces them to $0.8\sigma$ and $1.6\sigma$, respectively (Table~\ref{tab:supp-robustness}).

\begin{table*}[ht!]
\centering
\caption{Phase-averaged residual ratios from AMS time-dependent fluxes.}\label{tab:phase-residual-ratios}
\begin{tabular}{ccc}
\toprule
Rigidity interval (GV) & $P_+$ for $e^+$--$p$ & $P_-$ for $\bar p$--$e^-$ \\
\midrule
1.00--1.92 & $1.011 \pm 0.004$ & $0.989 \pm 0.031$ \\
1.92--2.97 & $1.001 \pm 0.004$ & $0.980 \pm 0.018$ \\
2.97--4.02 & $1.006 \pm 0.004$ & $1.009 \pm 0.016$ \\
4.02--4.88 & $0.995 \pm 0.005$ & $0.992 \pm 0.009$ \\
4.88--5.90 & $1.006 \pm 0.005$ & $1.001 \pm 0.008$ \\
5.90--7.09 & $1.003 \pm 0.006$ & $0.997 \pm 0.008$ \\
7.09--8.48 & $1.009 \pm 0.006$ & $0.998 \pm 0.008$ \\
8.48--11.00 & $1.002 \pm 0.006$ & $1.003 \pm 0.007$ \\
11.00--16.60 & $1.005 \pm 0.006$ & $1.009 \pm 0.006$ \\
16.60--22.80 & $1.001 \pm 0.009$ & $1.009 \pm 0.008$ \\
22.80--41.90 & $1.018 \pm 0.010$ & $1.015 \pm 0.007$ \\
\bottomrule
\end{tabular}
\end{table*}

\subsection{Additional-component factorization}\label{subsec:appendix-factorization}

\begin{figure*}
\centering
\includegraphics[width=0.50\textwidth]{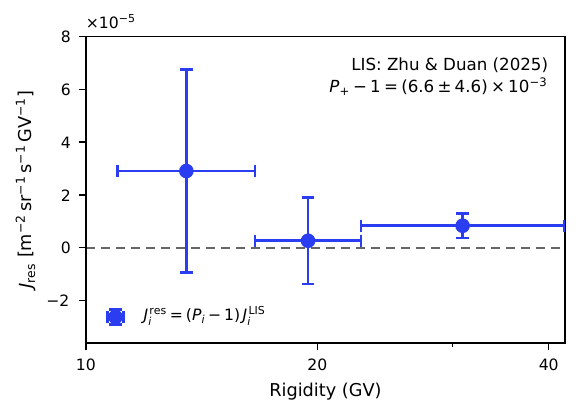}\hfill
\includegraphics[width=0.50\textwidth]{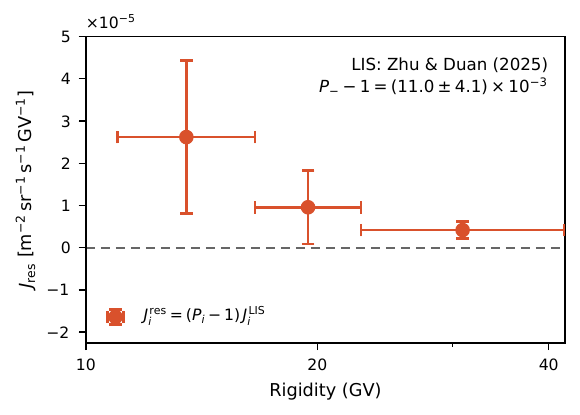}\makebox[0pt][l]{\hspace{1em}}
\caption{Unit-contrast equivalent component $J_i^{\rm res}(R)=[P_i(R)-1]J_i^{\rm LIS}(R)$ above $10\,{\rm GV}$. 
Left: positrons. Right: antiprotons. Both use the LISs of \citet{ZhuDuan2025}. Error bars propagate only the phase-ratio uncertainties. The dashed line marks zero. 
For a fixed $P_i-1$, the inferred source amplitude scales inversely with the differential transmission $\eta_{i,\rm polar}-\eta_{i,\rm eq}$, within the small-fraction approximation.
}
\label{fig:residual-lis}
\end{figure*}

A polarity-associated residual from a static additional component requires its spectral shape to respond differently to solar modulation than the smooth background, because transport acts on the total local-interstellar spectrum irrespective of source identity. Let $h\in\{\mathrm{polar},\mathrm{eq}\}$ denote the ordering used in $P_i$. The near-Earth flux is
\begin{equation}
\begin{aligned}
J_{i,h}^{\rm 1AU}(R)
 &=\mathcal{T}_{i,h}\!\left[J_i^{\rm bg}+J_i^{\rm src}\right](R)\\
 &=\mathcal{T}_{i,h}\!\left[J_i^{\rm bg}\right](R)
  +\mathcal{T}_{i,h}\!\left[J_i^{\rm src}\right](R),
\end{aligned}
\label{eq:flux-decomp}
\end{equation}
where $\mathcal{T}_{i,h}$ is the linear heliospheric transport operator for fixed transport coefficients, $J_i^{\rm bg}$ is the smooth background spectrum, and $J_i^{\rm src}$ is an additional component. Define the local-interstellar fraction $f_i^{\rm src}(R)=J_i^{\rm src}(R)/J_i^{\rm bg}(R)$ and the effective source-to-background transmission ratio
\begin{equation}
\eta_{i,h}(R)=
\frac{\mathcal{T}_{i,h}[J_i^{\rm src}](R)/J_i^{\rm src}(R)}
     {\mathcal{T}_{i,h}[J_i^{\rm bg}](R)/J_i^{\rm bg}(R)}.
\end{equation}
If the same-charge baseline removes the phase dependence of the smooth target component relative to the reference species, then
\begin{equation}
\begin{aligned}
P_i(R)
 &=\frac{1+f_i^{\rm src}(R)\eta_{i,\rm polar}(R)}
         {1+f_i^{\rm src}(R)\eta_{i,\rm eq}(R)},\\
P_i(R)-1
 &\simeq f_i^{\rm src}(R)
 \left[\eta_{i,\rm polar}(R)-\eta_{i,\rm eq}(R)\right]
\end{aligned}
\label{eq:fsrc}
\end{equation}
for $f_i^{\rm src}\ll1$. 
Equation~(\ref{eq:fsrc}) assumes that the baseline exactly removes the smooth target/reference response without absorbing the source contribution.
A residual background mismatch would add a zeroth-order term. The observable constrains $f_i^{\rm src}(\eta_{i,\rm polar}-\eta_{i,\rm eq})$, leaving the two factors degenerate.

For unit differential contrast, $\eta_{i,\rm polar}-\eta_{i,\rm eq}=1$, Equation~(\ref{eq:fsrc}) defines the equivalent component $J_i^{\rm res}(R)=[P_i(R)-1]J_i^{\rm LIS}(R)$. 
Figure~\ref{fig:residual-lis} uses the numerical tables for the positron and antiproton LISs of \citet{ZhuDuan2025}, supplied directly by C.~R.~Zhu. We convert the differential fluxes from per GeV to per GV and evaluate them at the geometric center of each rigidity bin.
In the linear estimate, $f_i^{\rm src}$ scales inversely with $\eta_{i,\rm polar}-\eta_{i,\rm eq}$, so a contrast comparable in magnitude to $P_i-1$ gives $f_i^{\rm src}$ of order unity, beyond the small-fraction approximation.

\bibliographystyle{aasjournalv7}
\bibliography{ms}

\end{document}